\documentclass[12pt,preprint]{aastex}
\newcommand{\bdv}[1]{\mbox{\boldmath$#1$}}

\def\au{{\rm au}} 
 
\def\kms{{\rm km}\,{\rm s}^{-1}}
\def\masyr{{\rm mas}\,{\rm yr}^{-1}}
\def\kpc{{\rm kpc}}
\def\mas{{\rm mas}}

\def\muas{\mu{\rm as}}

\def\pc{{\rm pc}}

\def\rel{{\rm rel}}

\def\eff{{\rm eff}}

\def\hel{{\rm hel}}
\def\geo{{\rm geo}}
\def\e{{\rm E}}
\def\bpi{{\bdv\pi}}
\def\bmu{{\bdv\mu}}
\def\balpha{{\bdv\alpha}}

\def\btheta{{\bdv\theta}}

\def\bP{{\bf P}}
\def\bv{{\bf v}}

\begin{document}
\title{A 2\% Mass Measurement of Microlensing Planet OGLE-2017-BLG-1434Lb
From Keck Imaging}

\author{\textsc{
Yoon-Hyun Ryu$^{1}$,
Zhixing Li$^{2,3}$,
Zexuan Wu$^{4,5}$,
Andrew Gould$^{6}$,
Weicheng Zang$^{2}$,
Sun-Ju Chung$^{1}$,
Subo Dong$^{4,5,7}$,
Cheongho Han$^{8}$, 
Chung-Uk Lee$^{1}$, 
Shude Mao$^{2}$,
Qiyue Qian$^{2,9}$,
Yossi Shvartzvald$^{10}$,
Sean Terry$^{11,12}$,
Hongjing Yang$^{2}$
\\
%(The KMTNet Collaboration)\\
} }

%----------------------------------------------------------------
\affil{$^{1}$Korea Astronomy and Space Science Institute, Daejon
34055, Republic of Korea; yhryu@kasi.re.kr}

\affil{$^{2}$Department of Astronomy, School of Science, Westlake University, 600 Dunyu Road, Xihu District, Hangzhou 310030, Zhejiang Province, P.R.\ China; lizhixing@westlake.edu.cn}

\affil{$^{3}$Westlake Institute for Advanced Study, 18 Shilongshan Road, Xihu District, Hangzhou 310024, Zhejiang Province, P.R. China}

\affil{$^{4}$Department of Astronomy, School of Physics, Peking University, 5 Yiheyuan Road, Haidian District, Beijing 100871, People's Republic of China}

\affil{$^{5}$Kavli Institute for Astronomy and Astrophysics, Peking University, 5 Yiheyuan Road, Haidian District, Beijing 100871, People's Republic of China}

\affil{$^{6}$Department of Astronomy, Ohio State University, 140 W.
18th Ave., Columbus, OH 43210, USA}

\affil{$^{7}$National Astronomical Observatories, Chinese Academy of Science, 20A Datun Road, Chaoyang District, Beijing 100101, China}

\affil{$^{8}$Department of Physics, Chungbuk National University, Cheongju 28644, Republic of Korea}

\affil{$^{9}$Department of Astronomy, Tsinghua University, Beijing 100084, China}

\affil{$^{10}$Department of Particle Physics and Astrophysics, Weizmann Institute of Science, Rehovot 7610001, Israel}

\affil{$^{11}$Code 667, NASA Goddard Space Flight Center, Greenbelt, MD 20771, USA}

\affil{$^{12}$Department of Astronomy, University of Maryland, College Park, MD 20742, USA}

\begin{abstract}

  We resolve the lens and source of the planetary microlensing event
  OGLE-2017-BLG-1434 in Keck OSIRIS adaptive optics (AO) imaging taken
  $\Delta t=8.914$ years after peak.  We convert the measured
  heliocentric proper motion to the geocentric frame by incorporating
  the geocentric Einstein timescale, $t_\e$, from the light curve, and
  thereby obtain both the Einstein radius, $\theta_\e= 1.335\,\mas\pm
  1.0\%$, and the geocentric direction of lens-source motion, $\Phi_\pi
  = 74.8^\circ\pm 0.6^\circ$ (north through east).  The latter is
  combined with the ``one-dimensional'' light-curve measurement of the
  vector microlens parallax, $\bpi_\e$, to yield $\pi_\e=0.421\pm
  1.0\%$, and so to measurements of the host and planet masses,
  $M_{\rm host} =0.390\,M_\odot \pm 1.4\%$, $m_{\rm pl} =
  7.88\,M_\oplus\pm2.0\%$, and system distance, $D_L=1.464\,\kpc \pm
  1.4\%$.  These results are in serious conflict with the ``traditional''
  AO method based on combining $\theta_\e$ and the lens magnitude, $K_L$: 
  several calibrations all yield $K_L$ values that are at least 0.3 mag too
  bright, which then imply lens masses at least 25\% bigger
  than the measured mass.
  These cannot be resolved by the (much larger) statistical errors of
  the traditional method.  The conflict may involve issues of calibration and/or
  errors in the empirical mass-luminosity relation, a set of problems that
  could more broadly affect the traditional method, variants of which will be
  used by Roman to measure the planetary mass function.
\end{abstract}


\section{{Introduction}
\label{sec:intro}}

Mass measurements by high-resolution late-time observations of
microlensing events were pioneered by \citet{alcock01}, who obtained
{\it Hubble Space Telescope (HST)} images of the second published
event, MACHO-LMC-5.  From the very beginning, this work has exposed,
and also helped settle, fundamental questions in microlensing.  For
example, \citet{alcock01} found a seeming contradiction between their
photometric estimate of the mass of the (newly resolved) lens compared to their
mass estimate from microlensing parameters
\begin{equation}
  M = {\theta_\e\over\kappa\pi_\e};\quad
  \pi_\e ={\pi_\rel\over\theta_\e};\quad
  \theta_\e=\sqrt{\kappa M\pi_\rel},
  \label{eqn:thetaepie}
\end{equation}
where $\pi_\e = |\bpi_\e|$, $\bpi_\e=\pi_\e(\bmu_\rel/\mu_\rel)$ is the
microlens parallax vector, $\theta_\e$ is the angular Einstein radius,
$(\pi_\rel,\bmu_\rel)$ are the lens-source relative parallax and proper
motion, and $\kappa\equiv 4\,G/c^2\au\simeq 8.144\,\mas/M_\odot$.
In their case, $\bpi_\e$ was derived purely from the original
lightcurve, while they found, $\theta_\e$,
\begin{equation}
  \theta_\e=\mu_\rel t_\e;\qquad \bmu_\rel = {\Delta \btheta\over \Delta t},
  \label{eqn:thetae}
\end{equation}
from their measurement of $\bmu_\rel$ (derived by measuring the 
lens-source separation $\Delta\btheta$ after elapsed time $\Delta t$)
combined with the Einstein timescale, $t_\e$, measured from the original
light curve.  That is, the very first such measurement exposed a severe
conflict: Equation~(\ref{eqn:thetaepie}) predicted a brown-dwarf lens, in which
case it could not have been imaged at all.  This conflict was resolved by
\citet{gould04}, who discovered a generic discrete degeneracy in the $\bpi_\e$
plane (along the $\pi_{\e,\perp}$ direction) and showed that the alternative
solution was in good agreement with the photometric mass measurement.
Here, $\bpi_\e = (\pi_{\e,\parallel},\pi_{\e,\perp})$ is the decomposition of
$\bpi_\e$ into components that are, respectively, parallel and perpendicular
to the direction of the Sun at the peak of the event, $t_0$.

About 14 years later, \citet{ob05169ben} and \citet{ob05169bat} pioneered
the application of this method to planetary events, using {\it HST} and
adaptive optics (AO) observations from Keck, respectively.  Similar to
\citet{alcock01}, their target was an event, the fourth published
microlensing planet OGLE-2005-BLG-169, that had occurred almost a
decade earlier.  In both cases, it was necessary to wait a sufficient
time for the source and lens to separate in order to permit their resolution.

For both events, it was possible to judge how long to wait, but by very
different indicators.  OGLE-2005-BLG-169, like roughly half of all planetary events \citep{jung23,gould27}, had a measurement of $\theta_\e$
(hence $\mu_\rel=\theta_\e/t_\e$) from the discovery paper
\citep{ob05169}, and thus a ``known'' wait time (depending on exactly
what the lens-source flux ratio turned out to be) of
$\Delta t\sim  {\rm FWHM}/\mu_\rel$, where FWHM is the  full width at
half maximum of the Keck (or {\it HST}) point-spread function (PSF).

MACHO-LMC-5, like the overwhelming majority of single-lens events,
lacked any such measurement.  However, it did have a $\pi_\e=3.9$ measurement
from the light curve, albeit unpublished and albeit later shown to be
too large by about a factor of two.  From Equation~(\ref{eqn:thetaepie}),
there is a strict relation between lens mass, parallax, and proper motion
\citep{gould23},
\begin{equation}
  \mu = \kappa M{\pi_\e\over t_\e}= 29\,\masyr\,
      {M\over 0.08\,M_\odot}\,{\pi_\e\over 3.9}
      \biggl({t_\e\over 32\,\rm d}\biggr)^{-1},
  \label{eqn:mvsmu}
\end{equation}
where $t_\e=32\,$d was the timescale of the event.  Thus if the lens were
massive enough to be luminous, it would be separated by at least 175 mas
at the time of the observations.

Thus, without anyone (as far as we know) taking note of it, the field
of high-resolution mass measurements, by its first two applications,
divided all microlensing events into two great classes, those that
have an indication of their proper motion, and those that do not.

Over the ensuing decade, the number of Keck AO mass measurements
grew slowly, being constrained (at least initially) by
both the long wait times and the very slow pace of early
microlensing-planet detections, 2003-2010.  \citet{ryu27} analyzed the 17
such Keck $K$-band measurements made by a group led by
J.-P. Beaulieu and D.P. Bennett, and extracted an ``envelope function''
that predicts observability as a function lens-source flux ratio and
separation.

This still relatively small sample continues to provide insight into many
questions, including some of a fundamental nature.  One such question is:
does the basic method, i.e., simultaneous measurement of the lens $K$-band
flux and the lens-source separation $\Delta\theta$ (and hence
$\theta_\e=[\Delta\theta/\Delta t]t_\e$) necessarily lead to a unique
mass measurement?  Certainly there are ``two equations and two unknowns'', i.e.,
two relations between mass and distance, so there is enough information content.
But that does not prove uniqueness.  \citet{masada} showed that generically
there were two solutions, but that in four of the events then available, the
second solution was subluminous (hence, unlikely).  More importantly, he showed
that for the remaining two events, (OGLE-2005-BLG-071 and OGLE-2012-BLG-0950),
the two constraining relations were tangent, leading to a long continuous
degeneracy in the mass-distance plane.  The ultimate cause of this
degeneracy lies in the physics of M dwarfs, which lead to a relation between
mass and $K$-band luminosity: $L_K\propto M^2$.  See his Figures~3 and 5.

In both of these cases, the original papers
\citep{ob05071b,ob120950b}, respectively, laid great emphasis on the
fact (highlighted by figures) that their high-resolution images had
contracted the light-curve-based $\bpi_\e$ contours from very
elongated (``one-dimensional'') structures that could not (by
themselves) strongly constrain the lens mass, to very compact
structures, which could.  However, they did not ask what role was
played in this contraction by the lens flux measurement versus the
proper-motion-direction measurement separately.  This only became
clear when \cite{masada} initially analyzed these two events in the
``traditional way'' (only using the lens flux and Einstein radius),
and then added in the measurement of the proper-motion direction.
This explicitly showed that the last was critical.  See his Figure~6.

At this point, we can summarize that late-time high-resolution imaging
generates three numbers that can be combined in different ways to yield
two nearly-independent estimates of the lens mass and distance,
and either method may prove superior in individual cases.
The three numbers that are
initially extracted are the lens-flux (e.g., $K_L$) and the (vector)
heliocentric lens-source relative proper motion, $\bmu_{\rel,\hel}$.
The latter can be converted to the geocentric proper motion
$\bmu_{\rel,\geo}$, albeit
with a weak dependence on the still unknown $\pi_\rel$, and then
to two other numbers, its direction,
${\hat\bmu}_{\rel,\geo}={\hat\bpi}_\e$, and 
$\theta_\e=\mu_{\rel,\geo}t_\e$, where $t_\e$ is derived from the original
light curve.  The three numbers are then $(K_L,\theta_\e,,{\hat\bpi}_\e)$.
The first two yield the mass and distance by the traditional method
pioneered for planets by \citet{ob05169bat} and \citet{ob05169ben}.
The last can yield a precise measurement of $\bpi_\e$ in cases for
which a 1-D $\bpi_\e$ measurement is already derived from light curve,
which can then be combined with $\theta_\e$ to yield
$M=\theta_\e/\kappa\pi_\e$ and $\pi_\rel=\theta_\e\pi_\e$
\citep{ob03175,gould14}.

Here, we present Keck AO observations of OGLE-2017-BLG-1434, a relatively
bright, long, event, with a low mass-ratio planet $q\sim 6.1\times 10^{-5}$,
which yielded precise measurements of both $\theta_\e$ and $\bpi_\e$ and
hence (seemingly), a precise measurement of the mass of the planet host
$M=\theta_\e/\kappa\pi_\e=0.23\,M_\odot$ and so of the planet $m_p=4.5\,M_\oplus$
\citep{ob171434}.  Almost exactly as in the case MACHO-LMC-5 \citep{alcock01},
this initial precise measurement proves too low by a factor two.  What is
more startling is that the reasons for these errors are deeply related in the
two cases: both are due to errors in $\pi_{\e,\perp}$, although by different
paths.  In fact, we will argue in this paper, that issues related to
$\pi_{\e,\perp}$ are seriously underestimated.  And therefore, we conclude this
introduction with some brief background on this ``arcane'' quantity.

\subsection{{$\pi_{\e,\perp}$}
\label{sec:pieperp}}

The microlens parallax $\bpi_\e=\pi_\e(\bmu_\rel/\mu_\rel)$
is a 2-D vector\footnote{Here, we are implicitly adopting the geocentric
frame defined by \citet{gould04}, which is an inertial frame.
However, everything that is said here could equally well apply to any
inertial reference frame, in particular the heliocentric frame.  But then it
must be kept in mind that $\bmu_\rel$ changes (in particular, its direction)
when transforming from one inertial frame to another, meaning that the
direction of $\bpi_\e$ will be different in the new frame, although its
magnitude will be the same.}  and therefore can,
in principle, be expressed in many ``equally good'' forms, for example,
in equatorial coordinates $(\pi_{\e,N},\pi_{\e,E})$ or polar coordinates
$(\pi_\e,\Phi_\pi)$.  In this context, the $(\pi_{\e,\parallel},\pi_{\e,\perp})$
decomposition, first written down by \citet{gould04}, appears as a
cumbersome curiosity at best, and a self-indulgent idiosyncrasy of
microlenser black belts at worst.  For one thing, each event has its
own ``parallel direction'' (i.e., projected position of the Sun at $t_0$),
so the mere introduction of these coordinates requires the additional
specification of this preferred direction.  Moreover, when equatorial
coordinates are adopted (and in the geocentric frame), the $\bpi_\e$ contours
generally appear elongated along the $\pi_{\e,\perp}$ direction,
so the additional specification of this direction appears superfluous,
and actually something of a nuisance.  And indeed the contours
immediately make clear what appears to be the major fact about the
$(\pi_{\e,\parallel},\pi_{\e,\perp})$ decomposition, i.e., that
the statistical errors in the $\pi_{\e,\perp}$ direction are substantially
larger than in the $\pi_{\e,\parallel}$ direction.

It is not generally appreciated that the origins of this error-bar asymmetry
were first laid bare by the revolutionary mathematical treatment
of \citet{smp03}, who made a detailed analysis of the fourth order
Taylor expansion of the observed lens-source separation as a function of
time.  Although the basic results described below are fully present in
the \citet{smp03} treatment, they are expressed in cumbersome polar
coordinates.  Hence, we follow the \citet{gould04} ``translation'' of
these results into modern terms.  To then simplify the issues, \citet{gould04}
considered a high-magnification event, $u_0\rightarrow 0$, and derived the
following Taylor expansions for lens-source separation $u$ (normalized by
$\theta_\e$),
\begin{equation}
  u^2 = \sum_{i=2}^4 C_i (t-t_0)^i;\qquad C_2 = t_\e^{-2};
  \qquad C_3=\alpha{\pi_{\e,\parallel}\over t_\e};
  \qquad C_4={\alpha^2\over 4}(\pi_{\e,\parallel}^2+\pi_{\e,\perp}^2),
  \label{eqn:citi}
\end{equation}
where $\balpha$ is Earth's acceleration projected on the plane of the
observations at $t_0$, and where we have dropped the next-order (``jerk'')
terms that were introduced by \citet{gould04} because they are not
relevant in the present context.

The point about Equation~(\ref{eqn:citi}) that is comparatively well
understood is that $\pi_{\e,\parallel}$ enters at third order in time,
whereas $\pi_{\e,\perp}$ only enters at fourth order.  Therefore, unless the event
is extremely long, $t_\e\rightarrow 1\,$yr, the statistical errors in
$\pi_{\e,\perp}$ will be much larger than in $\pi_{\e,\parallel}$.  And this
prediction is confirmed nearly every time that parallax contours are
displayed in published papers.

However, what is less well understood is that Equation~(\ref{eqn:citi})
also predicts that $\pi_{\e,\perp}$ will be subject to much
larger {\rm systematic} errors than $\pi_{\e,\parallel}$.  Indeed, there is
very little analytic understanding of systematic errors, not only microlensing,
but in science generally, so it may be surprising that anything
definitive can be said about this issue.

If we, for the moment, restrict consideration to single-lens events
and simplify by considering only one observatory,
there are a total of eight parameters, which we may group as,
$(t_0,\pi_{\e,\parallel})$ and $(u_0,t_\e,\rho,f_s,f_b,\pi_{\e,\perp})$, in which
the first group (of two) are {\it odd} in $(t-t_0)$ and the second group
(of six) are {\it even} in $(t-t_0)$.  Parameters couple to one another,
mainly as even-with-even and odd-with-odd.  Indeed, it is well known
(particularly for high-magnification events) that the fractional errors in the
even-parameter combinations $t_\eff\equiv u_0 t_\e$,
$t_*\equiv \rho t_\e$, and $f_s t_\e$ are substantially smaller than those of
either parameter considered separately.  This means that if a systematic error
enters {\it any} even parameter, it can propagate to $\pi_{\e,\perp}$.
For example, suppose that the baseline flux $f_{\rm base} = f_s + f_b$
is affected long after the event is over by flux from a bright star
systematically entering the photometric aperture due to its proper motion.
This may affect $f_s$ and/or $f_b$ and, through them, $\pi_{\e,\perp}$.
Hence, one finds (so far only in unpublished work) that when one eliminates
parts of the data stream that are long after (or long before) the event,
the measurement of $\pi_{\e,\perp}$ can change and come into greater
agreement with other observatories that lacked such data to begin with.

By contrast, $\pi_{\e,\parallel}$ can only easily couple to $t_0$.  Usually,
the errors in $t_0$ are small, and being first order in $(t-t_0)$, they are
typically sensitive to a restricted range of the light curve, far from the
regions that impact $\pi_{\e,\parallel}$, particularly for high-magnification
events.  Hence, there is little chance of an adverse coupling.

The net result is that $\pi_{\e,\parallel}$ measurements can generally be
accepted at their relatively small statistical error bars, whereas
one should be ``on guard'' about $\pi_{\e,\perp}$ measurements, and (if possible)
obtain an independent measurement of the direction of $\bpi_\e$, which
together with a robust measurement of $\pi_{\e,\parallel}$, will generally yield
a full determination of $\bpi_\e$.

\section{{Keck Observations}
\label{sec:obs}}

We obtained Keck adaptive-optics (AO) imaging of
OGLE-2017-BLG-1434 on 2026 July 18, i.e.,
$\Delta t=8.914\,$yr after $t_0$, as determined in the discovery paper
\citep{ob171434}.  As they mention in their Footnote 1:
``The same microlensing event triggered an alert (OGLE-2017-BLG-1392)
on a different catalog star 1.08$^{\prime\prime}$ from
OGLE-2017-BLG-1434 ... 5.0 days earlier. We find that the source star
lies at (RA,Dec) = (17:53:07.25,$-30$:14:44.5), which is roughly half
way between these two catalog stars, but slightly closer to
OGLE-2017-BLG-1434''.  The observations were carried out
with OH-Suppressing Infrared
Imaging Spectrograph (OSIRIS) on the Keck I Telescope as part of the
2026A NASA Keck program (PIs: S.\ Terry \& W.\ Zang)
in the $K$ band, with a central wavelength of $2.172\,\mu{\rm m}$ and
a bandwidth of $0.416\,\mu{\rm m}$. OSIRIS provides a pixel scale of
$9.952\,{\rm mas\,pixel^{-1}}$ over a $20''\times20''$ FoV.  A total
of five frames were obtained, each consisting of five co-adds with an
individual exposure time of $18$~s.

We reduced the raw images using the Keck AO Imaging (KAI) pipeline
\citep{KAI}, including corrections for instrumental artifacts and
geometric distortion \citep{lu09,yelda10}. The observations were
calibrated with 5 sky frames, 10 flat-field frames, and 10 dark
frames.

The final stacked science image is shown in upper left panel in
Figure~\ref{fig:keck}. Near its center, one can see the three stars
mentioned by \citet{ob171434}, with the catalog stars for
OGLE-2017-BLG-1434 and OGLE-2017-BLG-1392 on the left and right
respectively.  Therefore, the middle ``star'' is the lens-source
combination of the microlensing event, for which a zoom is shown in
the upper right panel.

We can confirm that the two stars seen at the center of this zoom are the
source and lens, which are now moving apart, by comparing to the Keck image of
the same field taken on 2018 Aug 7 by \citet{blackman21}.  Their Figure~1
shows the same three stars but (being taken only a year after $t_0$),
the middle ``star'' remains an unresolved superposition of the lens and source.

\subsection{PSF Fitting}

We constructed the point-spread function (PSF) using the
\texttt{DAOPHOTII} software package. Because the AO PSF shows modest
spatial variations across the field, particularly in the diffraction
rings, we preferentially selected nearby stars with sufficiently high
signal-to-noise ratio (SNR) to characterize the PSF at the position
of the target. Specifically, the PSFs were constructed using five
reference stars located within $3.8''$ of the target, ranging in
brightness from $0.1$~mag fainter to $1.1$~mag brighter than the
target. The resulting PSFs have a full width at half maximum (FWHM) of
approximately $62\,\mas$.

We then fitted the target using the \texttt{DAOPHOT-MCMC} package
\citep{mb09319b}, which employs Markov chain Monte Carlo (MCMC)
sampling to determine the PSF model parameters. For each image, we
fitted a two-star PSF model within a $24\times24$ pixel region
centered on the target. The target region and the residuals after
subtracting the best-fit two-star PSF models are shown in the two lower
panels of Figure~\ref{fig:keck}.

Table~\ref{tab:keck} summarizes the parameters of the two-star PSF
model inferred from the MCMC posterior distributions. The reported
values are the posterior medians, with uncertainties corresponding to
the 16th and 84th percentiles.

%We measure a $K_{\rm s}$-band flux ratio of $q_{f,K_{\rm s}}=0.4994\pm0.0117$ and an angular separation of $\Delta\theta=86.00 \pm 0.75~{\rm mas}$. We label the brighter of the two resolved stars as Star~1 and the fainter component as Star~2, as shown in the lower panels of Figure~\ref{fig:keck}.

%A summary of the observation is given in Table~\ref{tab:keck}.

In the heliocentric frame, the lens is moving roughly east,
more precisely, at $79.71^\circ\pm 0.50^\circ$ (north through east).
The lens is brighter than the source by $\Delta K=-0.75\pm 0.03$ mag.
In principle, both of these measurements could lead to a mass measurement.
However, as we will show, only the measurement of $\bmu_{\rel,\hel}$
actually yields a precise mass measurement, so we focus on that first.

\section{{Contradiction Between Keck Image and Light-curve Analysis}
  \label{sec:contradiction}}

This image immediately leads to a severe problem: the direction derived from the
light-curve based
$\bpi_\e=(\pi_{\e,N},\pi_{\e,E})= (-0.586,+0.472)\pm(0.081,0.013)$,
i.e., $141^\circ\pm 6^\circ$ \citet{ob171434},
is $\sim 60^\circ$ from the Keck direction.
Such a 10-$\sigma$ discrepancy cannot be attributed to ordinary statistical
errors.

In Appendix~\ref{sec:systematics},
we recount our struggle to locate the origin of
this systematic error.  This is an important discussion, in particular
because we show that even if we had failed to find it, and had just
adopted the orientation that ``$\pi_{\e,\perp}$ is corrupted by unknown
systematics and only $\pi_{\e,\parallel}$ should be included in the
analysis'', the resulting mass error would have been only 5\% relative
to what is reported below.  However, this discussion is not germane to the
main issues of this paper, so we just report the result of that investigation.

The main problem was ultimately resolved simply by the routine re-reduction
of KMTNet photometry by the upgraded photometry pipeline \citep{yang24}.
However, this was not immediately recognized because there remained
two, unrelated problems with the KMTNet data.  First,
for three of the six KMTNet light-curve files, the event fell close to a
boundary between two amplifiers.  These amplifier regions
had slightly different mean responses, leading to a systematic offset
between measurements made when the event landed on one side of the boundary
compared to the other. Second (much more significantly),
for two of the lightcurves (both from one of the
three KMTNet observatories), the detector had developed a slight non-linearity
in 2018 that was not present in the previous two years.  In other words, if
we had just repeated the earlier analysis based on 2017-only data but with 
the new \citep{yang24} reductions, there would have been $1\,\sigma$ agreement
between the direction revealed by Keck and that of the light-curve based
$\bpi_\e$.  However, after importing the 2018 data,
their net effect was qualitatively
similar to the contaminating flux from the hypothetical
proper-motion star mentioned in Section~\ref{sec:pieperp}, which provides
another reason for caution when adding in out-of-season data.

\section{{Revised Light-curve Analysis}
  \label{sec:revised}}

The resulting light-curve parameters are given in Table~\ref{tab:1434parms},
and their $\bpi_\e$ contours are illustrated in Figure~\ref{fig:parallax}, which also
shows the direction of the lens-source relative proper motion in both
the heliocentric and geocentric frames.

%(pien,piee) = (0.0984,0.4077)+-(0.1027,0.0121)
%piepar = 0.4132; phipigeo = 15.7deg, pieperp=piepar*sin(15.7-3.7)=0.0859
%pie = 0.422.
%thetaE= 7.834*61.4/365 = 1.3178; pirel = 0.556
%murelgeo = (1.719,9.469) - 0.556*(-3.181,+15.232)/4.74 = (2.092,7.682)
%piepar = 0.4132; phipigeo = 15.2deg, pieperp=piepar*sin(15.2-3.7)=0.0824
%pie = 0.421
%thetaE= 7.959*61.4/365 = 1.339; pirel = 0.563
%murelgeo = (1.719,9.469) - 0.563*(-3.181,+15.232)/4.74 = (2.097,7.659)
%piepar = 0.4132; phipigeo = 15.3deg, pieperp=piepar*sin(15.3-3.7)=0.0816
%pie = 0.421
%thetaE= 7.940*61.4/365 = 1.336; pirel = 0.562

The conversion to the geocentric frame is essential because it
allows us to measure $\theta_\e=\mu_{\rel,\geo}t_{\e}$
and the direction of $\bpi_\e$, given that 
both $t_\e$ and $\bpi_\e$ are geocentric quantities.
This conversion is given by \citep{ob05071a},
\begin{equation}
  \bmu_{\rel,\geo}(N,E) = \bmu_{\rel,\hel} - {\pi_\rel\over\au}\bv_{\oplus,\perp}
  = (+2.097,+7.659) \pm (0.083,0.085)\,\masyr
  \label{eqn:hel2geo}
% (1.719,9.469) - (-3.181,+15.232)*0.562/4.74
\end{equation}
where $\bv_{\oplus,\perp}=(-3.181,+15.232)\,\kms$ is the transverse velocity of
Earth projected onto the plane of the sky at $t_0$.  We tentatively adopt
$\pi_\rel=0.562\,\mas$ (with zero error).
Equation~(\ref{eqn:hel2geo}) implies,
\begin{equation}
  \mu_\rel = 7.940\pm 0.085\,\masyr;\qquad
  \theta_\e = \mu_\rel t_\e = 1.335\pm 0.013\,\mas 
  \label{eqn:thetaeeval}
\end{equation}
where we have used $t_\e=61.4\pm 0.5\,$day from Table~\ref{tab:1434parms}.
Equation~(\ref{eqn:thetaeeval})
should be compared to the values derived from the light-curve analysis.
\citet{ob171434} originally obtained $\mu_\rel=8.1\pm 0.5\,\masyr$ and
$\theta_\e =1.40\pm 0.09\,\mas$.  Because the photometry was redone,
we also repeated the color-magnitude diagram (CMD) analysis and obtained
dereddened source parameters $[(V-I),I]_{S,0}=(0.773,18.49)\pm (0.025,0.04)$,
which imply an angular source size $\theta_*=0.677\pm 0.041\,\muas$, and hence
\begin{equation}
  \theta_\e={\theta_*\over \rho}= 1.438\pm 0.087\,\mas;\qquad
  \mu_\rel = {\theta_*\over t_*}=8.49\pm 0.51\,\masyr.
  \label{eqn:thetaemulc}
\end{equation}
That is, the AO imaging analysis agrees with the light curve analysis to
within $\sim 1\,\sigma$ of the latter's error bars, but is a factor 6 more
 precise.
 The two fundamental microlensing parameters and their product, are then
\begin{equation}
  \theta_\e = 1.336\,\mas \pm 1.0\%; \quad
  \pi_\e = 0.421\pm 1.0\%; \quad
  \pi_\rel = 0.562\,\mas\pm 1.4\%,
  \label{eqn:thetaepieeval}
\end{equation}
leading to 1.4\% errors in $M$ and similarly small errors
in other propagated quantities, in particular the system distance and the
planet mass,
\begin{equation}
  M = 0.390\pm 0.005\,M_\odot;\quad
    D_L = 1.464\pm 0.021\,\kpc;\quad
  m_{\rm pl} = 7.88\pm 0.16\,M_\oplus. .
  \label{eqn:fourq}
\end{equation}
Finally, from Equation~(\ref{eqn:hel2geo}), the direction of geocentric
proper motion, which is the same as that of the parallax vector, is
$\Phi_\pi= 74.8^\circ\pm 0.6^\circ$. See Figure~\ref{fig:parallax}.
 
\section{{``Failure'' of the Standard Method}
  \label{sec:fail}}

In principle, the AO observations provide us with three numbers,
i.e., the magnitude and direction of the 2-parameter heliocentric
proper motion, $\bmu_{\rel,\hel}$, and the $K$-band magnitude of the lens,
$K_L$.  In the previous sections we determined the lens mass and
distance by combining the first two numbers ($\bmu_{\rel,\hel}$) with
three geocentric parameters from the light curve ($\bpi_\e$ and $t_\e$),
while completely ignoring the $K_L$ measurement.

Here we attempt to take the opposite approach, i.e., using all three
numbers ($\bmu_{\rel,\hel}$ and $K_L$), plus a single geocentric parameter from
the light curve ($t_\e$) and completely ignoring the
light-curve based $\bpi_\e$.  Indeed this is the traditional
approach.  As mentioned in Section~\ref{sec:intro},
among the six cases studied by \citet{masada}, this approach worked well
in four cases, but for two others (OGLE-2005-BLG-071 and OGLE-2012-BLG-0950),
it resulted in a roughly factor-or-two range of lens masses within $1\,\sigma$.
In the end, a precise result was only possible by incorporating the
light-curve based $\bpi_\e$, which (when considered by itself) was a relatively
weak measurement in both cases.  See Figure~6 of \citet{masada}.

We begin by reviewing the entire process of the measurement in order
to explicitly understand how the various uncertainties enter.  We
follow the framework of Figure~1 from \citet{masada} by working in the
$M$--$\pi_\rel$ plane.  This is less intuitive than the $M$--$D_L$
plane, but it has several advantages from the standpoint of error
analysis, which is critically important here.  Note that if
$\theta_\e$ were actually measured, the $M$--$\pi_\rel$ relation would
be a straight line on a log-log plot.  However, as can be seen from
Figure~1 of \citet{masada}, this expectation radically fails at large
$\pi_\rel$, for reasons that will shortly become clear.

Following this framework, we vary $\pi_\rel$ as the independent parameter
and predict the observed $K_L$ mag at each value.  The values of $\pi_\rel$
for which this prediction is consistent with the observed $K_L$ constitute the
allowed range of this independent variable, and hence of all the
quantities, such as lens mass $M$, that are dependent upon it.

First, we determine $\theta_\e(\pi_\rel)$, which requires
two steps: applying Equation~(\ref{eqn:hel2geo}) to determine
$\bmu_{\rel,\geo}$, and calculating $\theta_\e =|\bmu_{\rel,\geo}|t_\e$.
This can be written as,
\begin{equation}
  \mu_{\rel,\geo} =\mu_{\rel,\hel}
  \biggl[1 -2{\pi_\rel\over\au}{v_{\oplus,\perp}\over\mu_{\rel,\hel}}\cos\psi+
 \biggl({\pi_\rel\over\au}{v_{\oplus,\perp}\over\mu_{\rel,\hel}}\biggr)^2\biggr]^{1/2},
%\simeq \mu_{\rel,\hel} -{\pi_\rel\over\au}v_{\oplus,\perp},
  \label{eqn:murelgeo1}
\end{equation}
which formally achieves its minimum at
$\pi_\rel=\mu_{\rel,\hel}(\au/v_{\oplus,\perp})\cos\psi=2.72\,\mas$.
Here, $\psi =
{\rm acos}(\bmu_{\rel,\hel}\cdot\bv_{\oplus,\perp}/\mu_{\rel,\hel}v_{\oplus,\perp})=22^\circ$.
It is also useful to approximate Equation~(\ref{eqn:murelgeo1}) as,
\begin{equation}
  \mu_{\rel,\geo}\simeq \mu_{\rel,\hel} -{\pi_\rel\over\au}v_{\oplus,\perp}\cos\psi
  = \biggl(9.624 - 3.044{\pi_\rel\over\mas}\biggr)\pm 0.085\,\masyr.
    \label{eqn:murelgeo2}
\end{equation}

We note that while
Equation~(\ref{eqn:murelgeo1}) gives the exact expression for
$\mu_{\rel,\geo}$, Equation~(\ref{eqn:murelgeo2}) gives an excellent
approximation to its uncertainty.  In particular, if $\mu_\rel$, as we will
recommence referring to it, is consistent with its light-curve based
evaluation, then this error is $\sim 1\%$.
We next obtain $\theta_\e = \mu_\rel t_\e$ where $t_\e=61.4\pm 0.5\,$d.
Adding these independent errors in quadrature implies that the
error in $\theta_\e$ (at fixed $\pi_\rel$) is 1.3\%.  And hence, the error
in $M=\theta_\e^2/\kappa\pi_\rel$ is 2.6\%.

For the next step we predict the lens absolute magnitude, $M_{K,L}(M)$, from
the analytic formula of \citet{benedict16}.  This entails two forms of error,
propagation and uniqueness of the mass-luminosity relation.  We obtain
the first from differentiation.  It is not illuminating to write down
the formula, but we note that at masses of $M=(0.2,0.3,0.4,0.5)\,M_\odot$,
a 2.6\% mass error propagates to a
$\sigma(M_K) = (0.046,0.049,0.060,0.073)$ mag error in absolute magnitude.

Regarding the second form of error, we first of all
point the reader to the upper panel of
Figure~22 in \citet{benedict16}, which shows the residuals.  Many points
closely hug the line of the mean relation, but a substantial minority
deviate by up to 0.1 mag.  Although this is a good general indicator
  of the stability of the $K$-band mass-luminosity relation, it is prudent
  to dig deeper into the causes of this scatter because the M dwarfs at
  several kpc might systematically differ from local samples in
  age or metal abundance.  However, regarding age, \citet{baraffe15} found
  almost no evolution of bolometric luminosity for ages 0.5--10 Gyr in the mass
  range $0.15<M/M_\odot<0.5$.  Regarding abundance, \citet{mann19} studied
  62 systems with $-0.49\leq {\rm [Fe/H]} < +0.49$ and found systematic
  variation in $M_K$ of at most a few hundredths.  See their Equation~(5) and
  their Table~6.
  They report that some
  theoretical isochrones, e.g., MESA, show larger trends, but that these
  are not supported empirically.
To minimize confusion, we do not
explicitly account for this form of error but simply note that it is not
implausible that any particular star could deviate by 0.1 or (conceivably)
a bit more.

Finally, it is possible that the mean empirical mass-luminosity
  relation might be impacted by small sample size and various
  observational problems.  For example, \citet{mann19} report (their
  Figure~23) that in the neighborhood $M\sim 0.4\,M_\odot$, their mean
  relation is dimmer than that of \citet{benedict16} (used here) by
  $\ga 0.1\,$mag.  We will directly address this issue further below, but do not
  treat it as a ``statistical error'' here.

%Moreover, in our application, we must at least entertain the possibility that M dwarfs are systematically different at smaller galactocentric distances than those in the \citet{benedict16} local sample.

The penultimate step is to predict $K_{L,0} = M_{K,L} + 5\log(D_L/10\,\pc)$,
where $D_L = \au/(\pi_\rel + \pi_S)$ and where we estimate
$\pi_S=121\pm 12\,\muas$ based on Table~1 of \citet{nataf13}, a bulge clump
absolute magnitude of $M_{K,\rm clump}=-0.12$, and a 10\% $(1\,\sigma)$
depth of the bulge.  This leads to a fractional distance error
$\sigma(D_L)/D_L=\sigma(\pi_S)/(\pi_\rel + \pi_S)$ and hence to an error
in $K_{L,0}$ that is $5/\ln 10= 2.17$ times larger. Specifically, for
$\pi_\rel = (0.2,0.4,0.6,0.8)\,\mas$, the corresponding errors are
$\sigma(K_{L,0})=(0.081,0.050,0.036,0.028)\,$mag.

Before proceeding to the next two steps (dust and calibration) that
will allow this prediction to be compared with observations, we pause
to display the predicted $K_{L,0}$ as a function of assumed $\pi_\rel$,
which is shown as a red curve in Figure~\ref{fig:calib}.

For the dust profile, we slightly modify Equation~(13) of \citet{ob120950b}.
We first fix the dust scale height at $h=100\,\pc$, but also take account
of the fact the Sun sits about 15 pc above the plane, so that the line
of sight only crosses the plane at about $D=410\,$pc, which is not
insignificant compared to $D_L\sim 1.5\,\kpc$.  We adopt a total extinction
of $A_{K,S} = 0.24$ \citep{gonzalez12}.  For reference,
$A_K(D_L=1.5\,\kpc)\sim 0.10\,$mag according to this dust model.

Regarding calibration, we found this issue to be quite thorny, which
we believe is ultimately rooted in the fact that the AO PSF varies
over the regions where one might find calibrating stars.  Our first
approach was to exploit the calibration of \citet{blackman21}, who
measured the star that lies just $0.5^{\prime\prime}$ to the east of
the event (see their Figure~1), finding $K=16.61$.  At the time of
their image (2018), the lens and source were effectively superposed
and so behaved like a single star.  We therefore carried out relative
photometry on their archived image, finding a 0.15 mag offset between
their star and our target, and so derived $K_{\rm tot,blackman} =
16.46$ and then (using the flux ratio from Table~\ref{tab:keck}),
obtained $K_{\rm L,blackman}=16.90$.  We plot this determination in
green on Figure~\ref{fig:calib}, where we see that it implies a lens
mass of $M=0.575\,M_\odot$.  In the absence of other information, and
relying totally on this ``standard method'' of mass measurement, we
would have simply ``declared victory'' and published the result.
However, first we noticed that this result was strongly at variance
with parallax-based measurement of Section~\ref{sec:revised}, which is
shown by a magenta star symbol in Figure~\ref{fig:calib}.  Second, we
noticed that this calibration failed to reproduce the expected
$K$-band source magnitude $K_S$.

This led us to attempt an  ``auto-calibration''.  From the dereddened optical
measurement $[(V-I),I]_{S,0}=(0.773,18.49)\pm (0.025,0.04)$ in
Section~\ref{sec:revised}, combined with the tables of \citet{bb88},
we derived $(V-K)_{S,0} = 1.697$ and therefore $K_{S,0}=17.57$.  Adding in
the $A_K=0.24$ extinction, this yields $K_{S,\rm pred}=17.81$.  By comparison,
applying the flux ratio to the Blackman calibration yields
$K_{S,\rm Blackman}=17.65$, i.e., a 0.16 mag discrepancy.  In the
``auto-calibration'' method, we calibrate to this source-flux prediction,
and hence derive 
\begin{equation}
  K_L = K_{S,\rm pred} + \Delta K =17.81 - 0.75 = 17.06,
  \label{eqn:auto}
\end{equation}
where $\Delta K = K_L-K_S = -0.75$ is the observed lens-source flux ratio
reported in Table~\ref{tab:keck}, which we show in cyan in
Figure~\ref{fig:calib}.

In the midst of this effort, NASA released the {\it Roman} commissioning
images of the Galactic center region, including a $K$-band image.  This
suffers from neither Keck's variable PSF, nor the somewhat awkward
multi-step process of the microlensing clump-based calibration.
It yielded $K_L=17.11$, i.e., very similar to our auto-calibration
method.  We represent it by blue lines in Figure~\ref{fig:calib}.

In our view, the implications of Figure~\ref{fig:calib} are sobering.
We first remark that the most comforting aspect of this diagram is itself
unsettling, namely the close agreement of the {\it Roman} and auto calibrations.
The formal errors on these are $\pm 0.08$ ({\it Roman}) and
$\pm 0.05$ (auto), although for the latter, $\pm 0.08$ is probably more
realistic.  There are good reasons to think that each is correct,
so the fact that they agree builds confidence in the result, which
then differs from the ``true'' (light-curve-based
$\bpi_\e$ + AO-based $\bmu_{\rel,\hel}$) mass by $\sim 25\%$.

The key point is that if this ``true mass'' measurement were not
available, we would have no indication that there was anything wrong
with the \citet{ob05169bat} ``standard method''.  One might question
how we know that this ``true mass'' is actually correct?  We will address
this in greater detail further below.

We have carefully tracked the statistical errors at each step of the
standard ($K_L$ plus $\theta_\e$) approach exactly to counter the
argument that this level of disagreement is due to ``normal
statistical errors''.  

Moreover, it is unsettling that the \citet{blackman21} calibration seems
to be in such strong disagreement with {\it Roman}.  The whole reason
that we adopted it after we confronted difficulties in our own
calibration efforts was that this team pioneered and has a
subsequent decade long track record in these measurements.  While not
too much can be garnered from a single case, it would be prudent to
check other historical cases against the newly available {\it Roman}
commissioning data.

Another possibility is that the empirical mass-luminosity
  relation of \citet{benedict16} might be in error.  Here, we are not
  referring to {\it statistical} differences between populations of
  stars, such as due to age and/or metallicity, which were discussed
  above.  Rather, we are focusing here on some unknown process in the
  assembly and fitting of empirical samples to form an analytic
  relation.  We ourselves had considered that any such effects would
  be minor, but in the course of preparing this section, we noticed a
  significant difference between the analytic representations of the
  mass-luminosity relations of \citet{benedict16} and \citet{mann19},
  in particular, near the lens mass (as determined in
  Section~\ref{sec:revised}).  To quantify this effect, we create a
  new version of Figure~\ref{fig:calib}, but using the \citet{mann19}
  mass-luminosity relation, which we present as
  Figure~\ref{fig:calibmann}.  As can be seen, the lens mass (under
  the {\it Roman} calibration) has come down from $M_{\rm
    Benedict+}=0.52\,M_\odot$ to $M_{\rm Mann+}=0.435\,M_\odot$, which
  is much closer to $M_{\rm true}=0.39\,M_\odot$, i.e., a gap that is
  small enough to plausibly be bridged by normal statistical errors
  of the type discussed above.

  While it is comforting that we are able ``construct a narrative''
  that plausibly reconciles the ($K_L$ plus $\theta_\e$) mass
  estimate of this section with ($\pi_\e$ plus $\theta_\e$) mass
  determination of Section~\ref{sec:revised}, this is not the same
  as saying that this photometric estimate is actually a measurement.
  There is no way we could have navigated the conflicting sources of
  information in this section without knowing the correct answer.
  In fact, we would not have even been motivated to look for these conflicts
  without finding that our naive photometric
  conclusions were in severe conflict with hard facts.
  
\section{{One Final Test: Xallarap}
  \label{sec:xallarap}}

In Section~\ref{sec:fail}, we confronted a severe conflict between
the mass measurements derived from the two nearly-independent methods
that were both carried out based on the same late-time high-resolution
imaging.  We came down firmly on one side, dismissed the other method
as ``flawed'', and searched for the possible processes by which it might
have been contaminated.

But is this correct?  According to Gilbert \& Sullivan (1878),
``things are seldom what they seem''.  Is there a some scenario 
that would cause us to underestimate the
lens mass by $\sim 20\%$, while leaving in tact the seemingly perfect
agreement between the directions of the light-curve based $\bpi_\e$
and the AO-based $\bmu_{\rel,\geo}$ seen in Figure~\ref{fig:parallax}?  If so, it
would require that the magnitude of $\bpi_\e$ be smaller
(by an amount, $\Delta\pi_\e$, that we will soon calculate) without
affecting its direction.  The apparent acceleration of the lens-source
relative motion that was observed and that we had attributed to this
``missing $\Delta\pi_\e$'' would have to be provided by ``something else''.

In fact, such ``fake parallax'' signals are easily generated by xallarap,
i.e., orbital motion of the source about an unseen companion
\citep{griesthu,han97}.  In principle, such a ``masquerade'' can be pulled off
with infinite precision by arranging that the source companion exactly
mimics Earth's orbit, including its period, inclination, and phase.
Such perfect Maxwell's demons do not exist in nature, but
if it were close enough, we might not have noticed the difference.

We now show that this hypothetical scenario does not stand up to scrutiny.

We start by asking, if the lens mass were $M=0.5\,M_\odot$ (as suggested by
the {\it Roman} calibration in Figure~\ref{fig:calib}) what values of
$\pi_\e$ and $\theta_\e$ would be required to reproduce the observed
$\bmu_{\rel,\hel}$?  We start by writing the standard relation between
$M$, $\pi_\rel$ and $\theta_\e$ (see also Equation~(\ref{eqn:hel2geo})),
\begin{equation}
  M={\theta_\e^2\over\kappa\pi_\rel}={(\mu_{\rel,\geo})^2 t_\e^2\over\kappa\pi_\rel}=
 {(\bmu_{\rel,\hel}-{\pi_\rel\over\au}\bv_{\oplus,\perp})^2 t_\e^2\over\kappa\pi_\rel},
  \label{eqn:1}
\end{equation}
which can be reorganized as a quadratic equation in $\pi_\rel$, 
\begin{equation}
  {v_{\oplus,\perp}^2 \over \au^2}\pi_\rel^2 -
  \biggl(2\mu_{\rel,\hel}{v_{\oplus,\perp}\over \au}\cos\psi +{\kappa M\over t_\e^2}
  \biggr)\pi_\rel  + \mu_{\rel,\hel}^2 =0,
\label{eqn:2}
\end{equation}
whose solution is (only the smaller root is physically relevant),
\begin{equation}
  \pi_\rel = {\au^2\over 2 v_{\oplus,\perp}^2}\bigg[
      2\mu_{\rel,\hel}{v_{\oplus,\perp}\over \au}\cos\psi +{\kappa M\over t_\e^2}
      - \sqrt{\biggl({\kappa M\over t_\e^2}\biggr)^2 +
          4\mu_{\rel,\hel}{v_{\oplus,\perp}\over \au}\cos\psi{\kappa M\over t_\e^2} -
          \biggl(2\mu_{\rel,\hel}{v_{\oplus,\perp}\over \au}\biggr)^2\sin^2\psi}
        \biggr]
\label{eqn:3}
\end{equation}
Numerically, one finds $\pi_\rel=0.470\,\mas$, which then implies,
$\theta_\e =\sqrt{\kappa M\pi_\rel} = 1.38\,\mas$ and
$\pi_\e =\sqrt{\pi_\rel/\kappa M} = 0.36$.  Hence, the missing acceleration
should be provided by the motion of the source in its orbit about
the center of mass of the source-companion system, with xallarap amplitude
$\xi=\Delta\pi_\e = \pi_{\e,0.39\,M_\odot}-\pi_{\e,0.50\,M_\odot} = 0.42-0.36=0.06$.

Thus, the physical size of the source orbit is $a_\xi=\xi {\hat r}_\e$ where
${\hat r}_\e \equiv D_S \theta_\e \rightarrow 11\,\au$ is the Einstein radius
projected on the source plane, and where we have assumed $D_S=8\,\kpc$.
That is, $a_\xi=\xi {\hat r}_\e=0.66\,\au$.

The source is near the bulge turnoff, so we adopt $M_S=1\,M_\odot$.
The xallarap effect should closely mimic the ``missing parallax'',
so the xallarap period should be similar to Earth's, $P_\xi\simeq 1\,$yr.
Combining Kepler's Third Law and Newton's Third Law, we obtain
\begin{equation}
  \biggl({[(1+Q)/Q]a_\xi \over\au }\biggr)^3 =
  \biggl({M_S(1+Q) \over M_\odot}\biggr)
  \biggl({P_\xi\over \rm yr }\biggr)^2,
\label{eqn:4}
\end{equation}
where $Q$ is the mass ratio of the companion relative to the source.
That is,
\begin{equation}
  {Q^3\over (1+Q)^2} = \biggl({a_\xi\over\au}\biggr)^3 \rightarrow 0.29,
\label{eqn:5}
\end{equation}
which would imply $Q=1.1$, and so $M=1.1\,M_\odot$, i.e., of comparable
brightness to the source unless it were a very rare massive white dwarf.
And the full orbital radius of the system would be
$a_{\rm tot} = [(1+Q)/Q]a_\xi \rightarrow 1.25\,\au$, meaning that the companion
would reach magnification $A\sim 9$ near the peak of the event, so that unless
the companion were a dark remnant, it would leave clear residuals in the
light curve.

In brief, we regard this concatenation of ``special circumstances'' to
be sufficiently improbable to reject this scenario.

%\begin{equation}
%\label{eqn:}
%\end{equation}

\section{{Conclusions}
\label{sec:conclude}}

We have presented an extremely precise (2\%) mass measurement ($m_{\rm
  pl}=7.88\,M_\oplus$) of the microlensing planet,
OGLE-2017-BLG-1434Lb, by combining precise measurements of
heliocentric lens-source relative proper motion, $\bmu_{\rel,\hel}$
(1\% in each direction) from Keck AO imaging, the geocentric Einstein
timescale $t_\e$ (0.8\%) and the parallel component of the geocentric
microlens parallax $\pi_{\e,\parallel}$, the latter two both
from the light curve.

This result is in significant conflict with the one we obtain from
the ``traditional'' AO method based on combining the lens magnitude
$K_L$ and the Einstein radius $\theta_\e$.  As we discuss, this conflict
may have wider implications for measuring planet masses from late-time
imaging of microlensing events.

We extensively discussed the role of systematic errors in the
transverse component ($\pi_{\e,\perp}$) of the microlens parallax
vector, $\bpi_\e$, beginning with their mathematical origin.
It is well known that $\pi_{\e,\perp}$ usually has far larger
{\it statistical} errors than $\pi_{\e,\parallel}$, but this is the
first discussion, to our knowledge, of the mathematical origins
of the {\it systematic} errors in this quantity, which we have shown
are closely related to those of the statistical errors.

This mathematical investigation was triggered by a severe
($10\,\sigma$) systematic error in $\pi_{\e,\perp}$ from the
discovery paper, which was made manifest by the conflict between
the direction of the lens-source separation on the Keck image and
that of $\bpi_\e$.  As we discuss in Appendix~\ref{sec:systematics},
the mere recognition of the corruption of $\pi_{\e,\perp}$
(without any hint of its cause) would have allowed us to reduce
the mass error from a factor $\sim 2$ to 5\%.  And an ad hoc
method (still with no physical understanding) yielded
a nearly perfect correction to the full parallax vector $\bpi_\e$,
as we subsequently confirmed by identifying (and correcting) the
true physical cause.

These results may have broader implications for microlens parallaxes,
particularly in the arena of black-hole searches.

%\begin{equation}
%\label{eqn:}
%\end{equation}

\acknowledgments
Z.L.\ and W.Z.\ acknowledge support by the National Natural Science
Foundation of China (Grant No. 12673075, PI: W.Z.). H.Y.\  acknowledges
support by the National Natural Science Foundation of China (Grant
No. 12603100, PI: H.Y.). Y.S.\ acknowledges support from BSF Grant
No. 2020740. This work is part of the ET space mission, which is funded
by the China's Space Origins Exploration Program. This work was
supported by a NASA-Keck PI Data Award, administered by the NASA
Exoplanet Science Institute. Data presented herein were obtained at
the W.M.\ Keck Observatory from telescope time allocated to the
National Aeronautics and Space Administration through the agency's
scientific partnership with the California Institute of Technology and
the University of California. The Observatory was made possible by the
generous financial support of the W.M.\ Keck Foundation. The authors
wish to recognize and acknowledge the very significant cultural role
and reverence that the summit of Maunakea has always had within the
indigenous Hawaiian community. We are most fortunate to have the
opportunity to conduct observations from this mountain. This research
has made use of the Keck Observatory Archive (KOA), which is operated
by the W.M.\ Keck Observatory and the NASA Exoplanet Science Institute
(NExScI), under contract with the National Aeronautics and Space
Administration.
Z.W. and S.D. are supported by the National Natural Science Foundation of China (Grant No. 12633012).
C.H. was supported by the National Research Foundation of Korea (RS-2025-21073000).
This research is partly supported by the National Science Foundation of China (Grant No. 12133005, SM and HY).
%
%This research has made use of the KMTNet system operated by the Korea
%Astronomy and Space Science Institute (KASI) and the data were obtained at
%three host sites of CTIO in Chile, SAAO in South Africa, and SSO in
%Australia.
%
%Work by C.H. was supported by the grant (2017R1A4A101517) of National Research Foundation of Korea.
%
%The OGLE project has received funding from the National Science Centre, Poland, grant MAESTRO 2014/14/A/ST9/00121 to AU.
%
%The MOA project is supported by JSPS KAKENHI Grant Number JSPS24253004, JSPS26247023, JSPS23340064, JSPS15H00781, and JP16H06287.
%

\appendix
\section{Search for Systematics}
\label{sec:systematics}

\begin{figure*}[h!]
    \centering
    \includegraphics[width=1.0\linewidth]{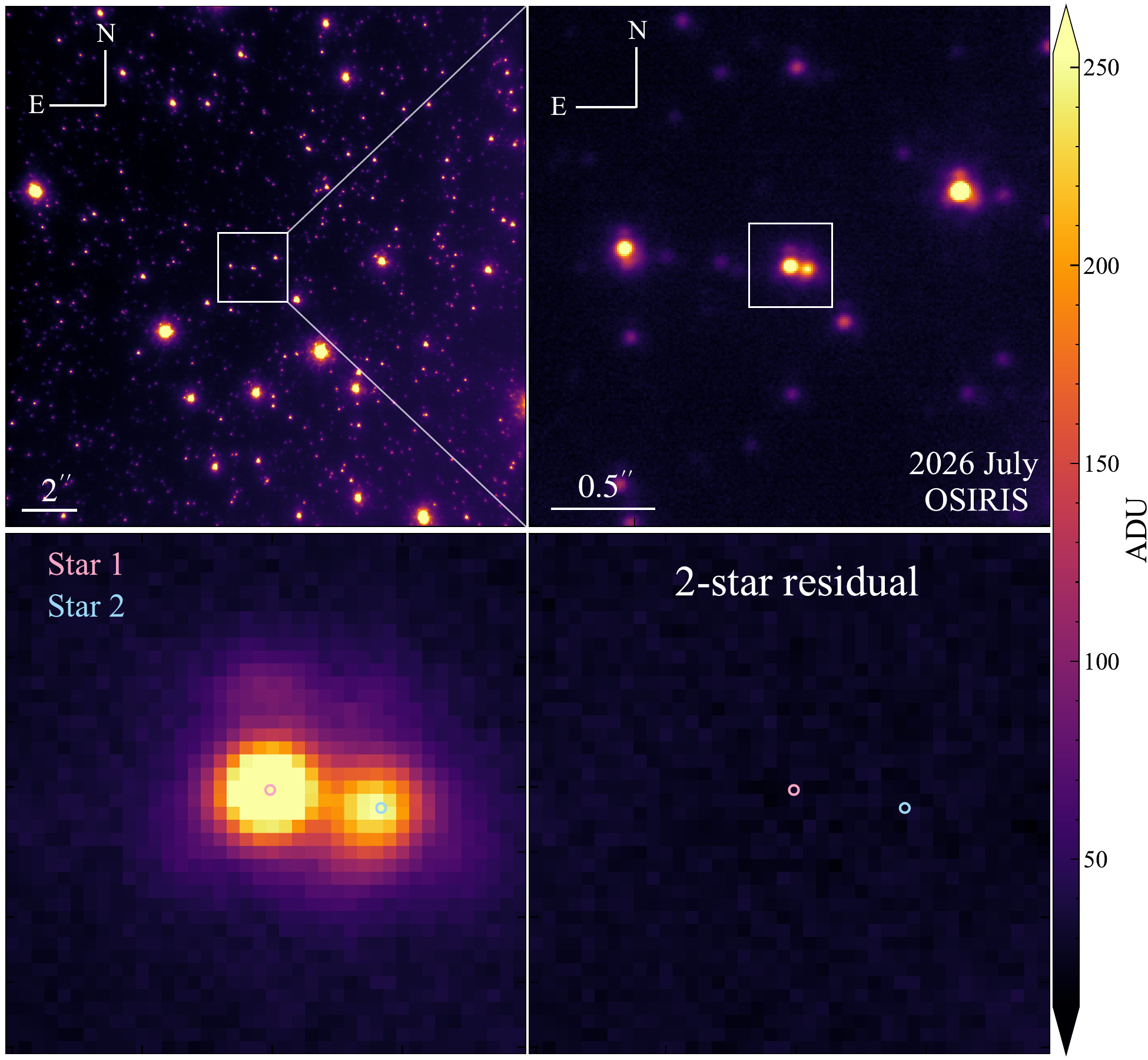}
    \caption{Keck OSIRIS $K$-band stacked image of OGLE-2017-BLG-1434 taken
    $\Delta t=8.914$ years after $t_0$, the peak of the event.
    Top Left: Wide-angle view.  The target is the middle star in the three-star
    dog leg near the center.  Top Right: Zoomed view of the dog leg.  The lens
    has clearly separated from the source, and is moving ENE.  Compare to
    the 2018 image of \citet{blackman21} (their Figure~1).  The two other
    stars (left and right) are at the catalog locations of the twin alerts
    OGLE-2017-BLG-1434 and OGLE-2017-BLG-1392, respectively, as predicted
    by \citet{ob171434} (their Footnote~1).  Bottom Left: Further zoom of
    the target, with the centroids of the lens and source marked in
    pink and blue, respectively.  Bottom Right: Target region after
    subtraction of the 2-star model.
  }
\label{fig:keck}
\end{figure*}

\begin{figure}
\plotone{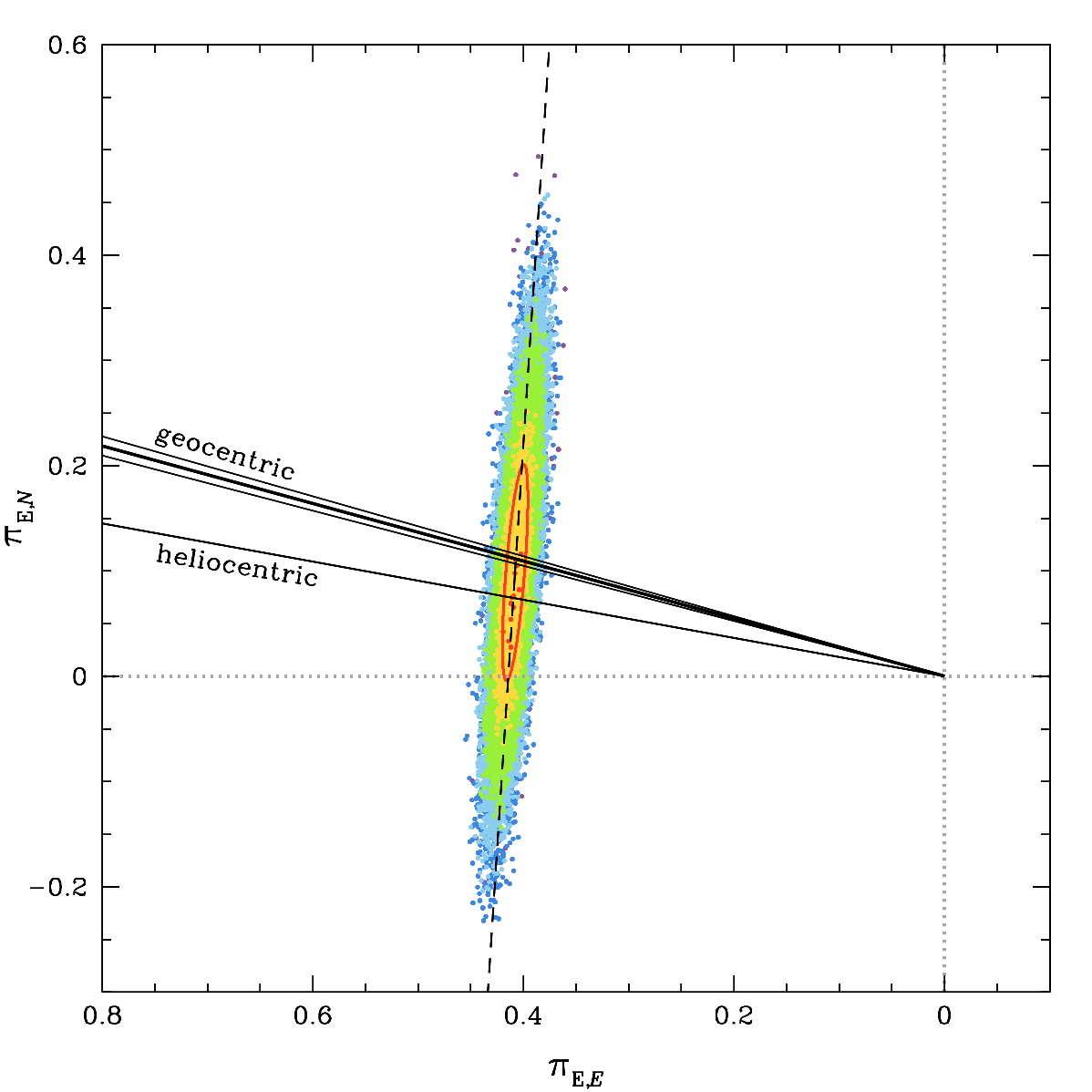}
  \caption{Comparison of the measurements of the light-curve-based
    microlens parallax, $\bpi_\e$ (scatter plot and 1-$\sigma$
    contour), and the AO-based geocentric lens-source relative
    proper-motion, $\bmu_{\rel,\geo}$ (solid lines).  Their directions are
    mathematically identical, making this a key observational test.
    The dashed line shows the direction perpendicular to the Sun at
    $t_0$ ($\pi_{\e,\perp}$), which is the main axis of not only
    statistical, but also systematic, errors.}
\label{fig:parallax}
\end{figure}

\begin{figure}
\plotone{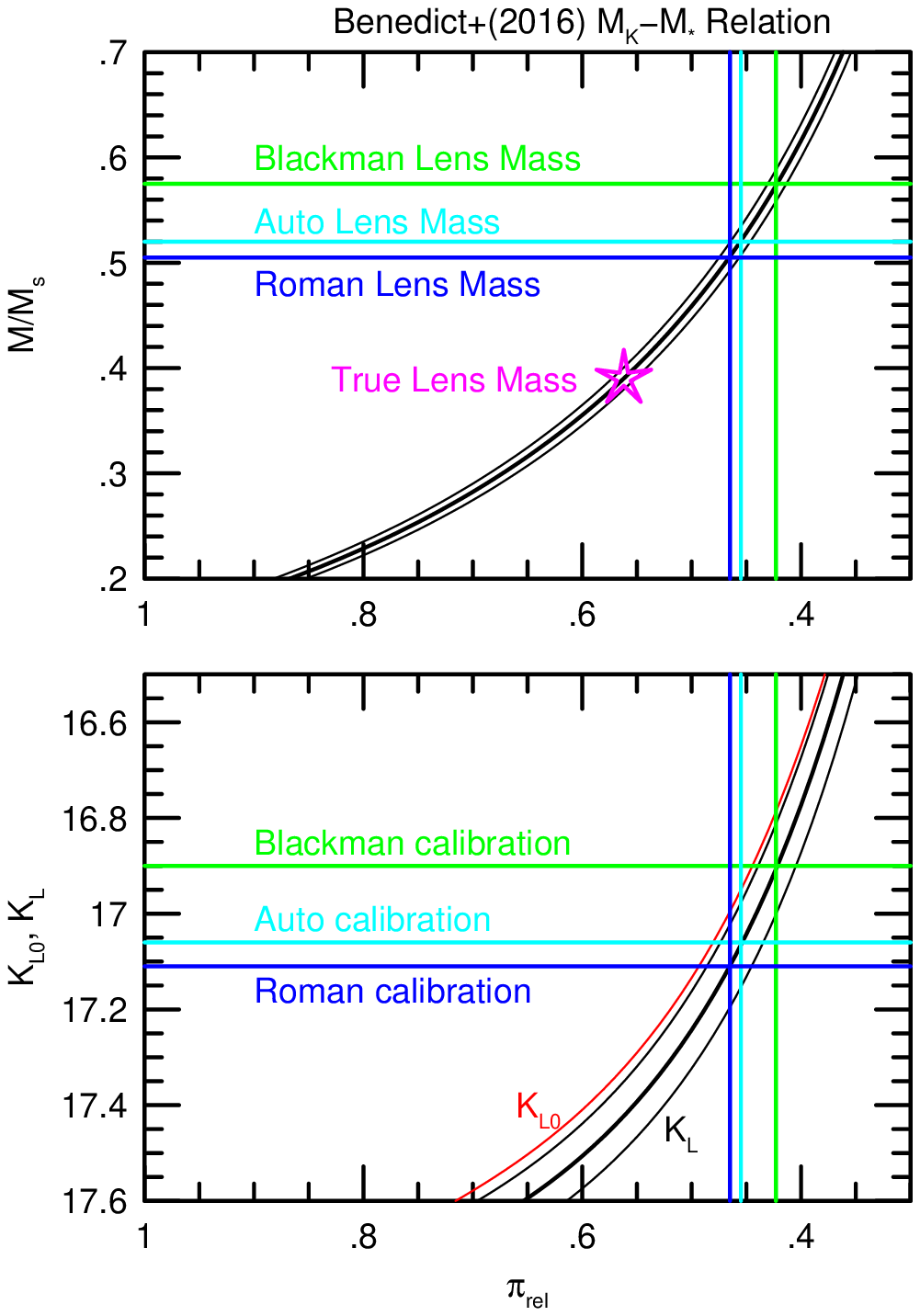}
\caption{Effect of flux calibration on the lens-mass determination of
  OGLE-2017-BLG-1434, assuming \citet{benedict16} mass-luminosity relation.
  Bottom: curves show $K_{L,0}$ (red) and $K_L$
  (black, with error range) as a function of $\pi_\rel$.  Calibrations of
  our Keck image using \citet{blackman21} (green), {\it Roman}
  commissioning data (blue), and our own ``auto-calibration'' (cyan).
  Top: $M$-$\pi_\rel$ curve (black, with error range) intersects these
  color-coded calibrations at various masses.  None agree with the true
  mass (magenta star) as determined in Section~\ref{sec:revised}.
}
\label{fig:calib}
\end{figure}

\begin{figure}
\plotone{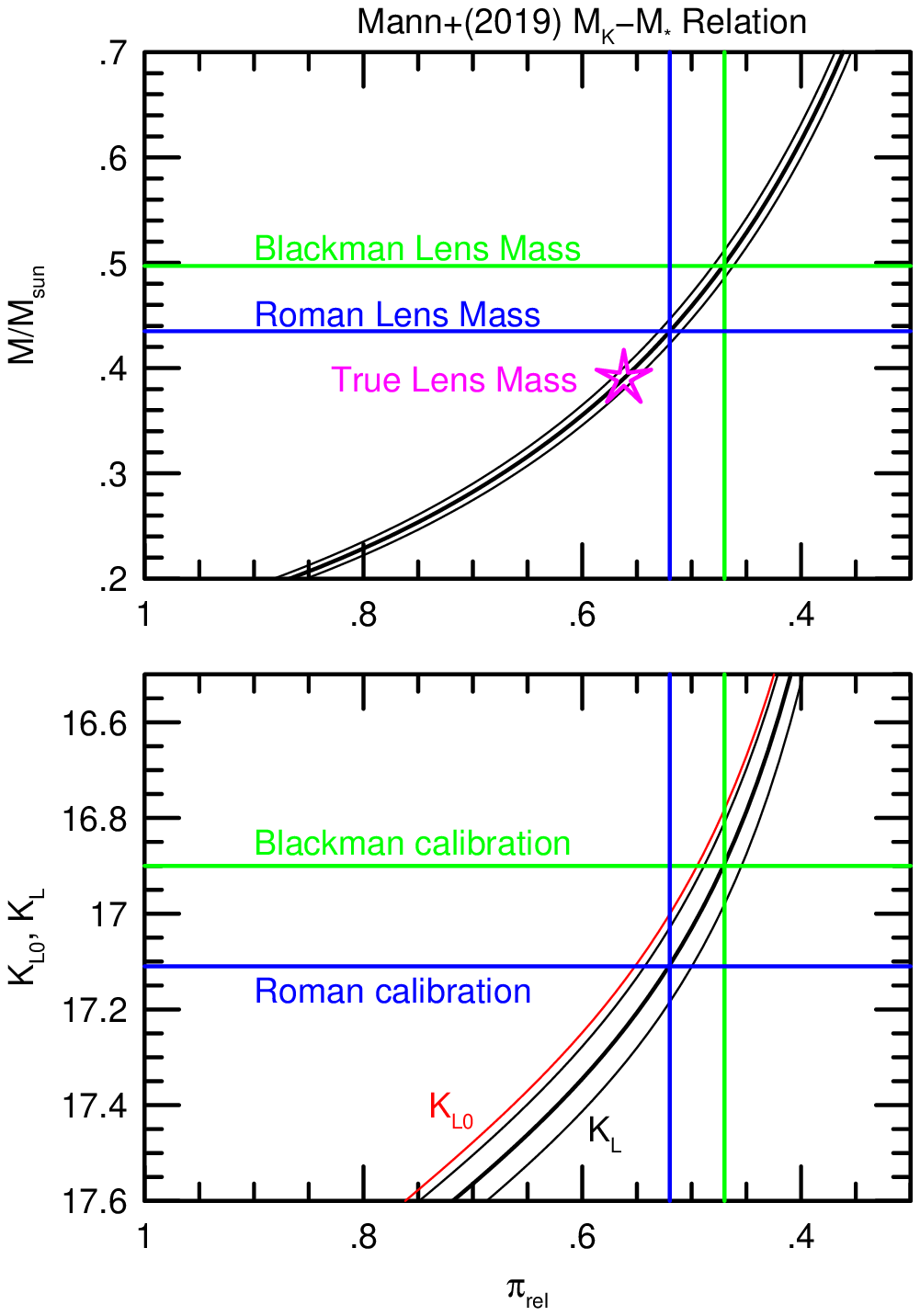}
\caption{Effect of flux calibration on the lens-mass determination of
  OGLE-2017-BLG-1434, assuming \citet{mann19} mass-luminosity
  relation.  Similar to Figure~\ref{fig:calib}, except that the
  ``auto-calibration'' lines have been removed to avoid clutter.  {\it
    Roman} (blue) now has much better agreement with the true mass
  (magenta star) as determined in Section~\ref{sec:revised}.}
\label{fig:calibmann}
\end{figure}

When we first looked at the Keck image (Figure~\ref{fig:keck}), it was
immediately obvious that the parallax measurement in the discovery paper
\citep{ob171434},
$\bpi_\e=(\pi_{\e,N},\pi_{\e,E})= (-0.586,+0.472)\pm(0.081,0.013)$,
pointed in a completely wrong direction, and therefore was almost certainly
the product of systematic errors.  Here we document our path toward
identifying the source of these systematic errors, and thus to correcting
them.

However, the most striking point of this Appendix is that long before we
were able to identify the source of the problem, we were able to
effectively correct the result.  This shows the power
of the understanding, presented in Section~\ref{sec:pieperp}, that
$\pi_{\e,\perp}$ is uniquely subject to systematic errors, a point that
may have wide implications for other difficult cases.

As we had suspected, the entire problem was in the KMTNet data.  A lot has
been learned about KMTNet reductions since 2018, leading to a complete
rewriting of the pipeline \citep{yang24}.  So, our first step was to
request re-reductions.  However, even before the results were back, we
guessed that $\pi_{\e,\perp}$ was corrupted, that all other parameters from
\citet{ob171434} were basically unaffected by this, and thus
they could be accepted
as is.  Then, from the direction of the Sun at $t_0$, $\Psi_\odot=-86.29^\circ$,
we calculated
\begin{equation}
  \pi_{\e,\parallel} = |\pi_{\e,E}\sin\Psi_\odot + \pi_{\e,N}\cos\Psi_\odot|
  = 0.433\pm 0.013 .
  \label{eqn:piepar}
\end{equation}
Next, because the true direction of $\bpi_\e$ was given by the
direction of $\bmu_{\rel,\geo}$ (whose calculation was very similar
to the one given in Section~\ref{sec:revised}, $\Phi_\pi=74.8^\circ$),
the angle between Earth's acceleration and the lens motion was
$|\Phi_\pi + \Psi_\odot| \simeq 11.5^\circ$.  Hence,
$\pi_\e = \pi_{\e,\parallel}/\cos 11.5^\circ = 0.441\pm 0.013$.  This is
only 5\% larger than the value reported in Equation~(\ref{eqn:thetaepieeval}).
The only other parameter that enters the full lens mass calculation is $t_\e$,
which (as we anticipated) ultimately changed by very little ($\sim 2.5\%$)
with the new reductions.  Hence, even if we had been unable to determine
the cause of the systematic errors, the final reported result would have
been approximately the same.

The new reductions were better, but $\Phi_\pi$ was still substantially
incorrect. Strangely, $\pi_{\e,\perp}$ lay far to the north of the
  Keck-based direction in the new reductions, instead of far to the south. 
The new reductions also failed a routine test that we have learned from
our work on black-hole searches (for which $\pi_{\e,\perp}$ often plays a critical
role).  That is, separate fits to different observatory/field combinations
yielded different $\bpi_\e$.  And (as often happens) all basically agreed on
$\pi_{\e,\parallel}$ but had substantially different values of $\pi_{\e,\perp}$.

A shot in the dark generated the first real breakthrough in our understanding:
we altered the fit to include terms for a slope in the baseline flux, one
for each data set, which is a standard technique to deal with
secular trends caused by flux from neighboring proper-motion stars
(although in this case, there was no evidence of contamination from any
such star).  This seemingly ad hoc change led to a huge improvement in the
fit, $\Delta\chi^2=196$, and it produced agreement with the Keck direction
to within $1\,\sigma$.  And in this case, the final value of
$\pi_\e$ would have differed from Equation~(\ref{eqn:thetaepieeval}) by
$\ll 1\%$.

However, before we could pursue this lead, discussions with Z.W.\ (who
was not originally a co-author) led to his realization that the
problem was plausibly an amplifier boundary.   [He is well
advanced in the analysis of an event, which was identified in a
black-hole search, for which an amplifier boundary had been
responsible for similar contamination of the data (Z.\ Wu et al., in
preparation)].  In fact, this proved to be something of a red herring:
  the target fell close to an amplifier boundary for three data streams,
  KMTA01, KMTS01, and KMTC01, but the first two (which generated more
  pronounced problems) had already been corrected in the new reductions,
  and the correction of the third actually had little impact.  However,
this also led him to carry out a further, image-level investigation,
which showed that, in addition, for one observatory (KMTC, in Chile),
the detector developed a non-linear response in 2018 that had not been
present in earlier years.  Because the 2018 data had not been used
  in the discovery paper \citep{ob171434}, we had actually {\it introduced}
  a new systematic error by including these 2018 data in the updated
  photometry.
As we mentioned in the main text, both of these
problems can produce trends that are reasonably approximated by a
slope, which was the reason for the ``shot in the dark'' success
described in the previous paragraph.  Once these problems were
identified, it was straightforward to correct them.  First, the 2018
KMTC data were simply eliminated from the fit.  Regarding the
amplifier boundary, we corrected the raw images: the pixels on one
side of the boundary were divided by the gain ratio of the two
amplifiers (which differs from unity by 0.1\%–4.5\%, depending on the
epoch), as measured from field stars that cross the boundary as the
pointing varies, this time for all three observatories.  That is,
the main correction was simply eliminating the 2018 KMTC data.
The amplifier-boundary correction reduced the remaining ``discrepancy''
from $1\,\sigma$ to near-$0\,\sigma$, which, while gratifying, is not
statistically significant.

%

% 0.0053 0.8599 -3.181 +15.232
% 0.1012 0.4785 -1.962 +25.796
\begin{deluxetable}{llrr}
\tablecolumns{4} \tablewidth{0pc}
\tablecaption{\textsc{Keck OSIRIS Measurement of OGLE-2017-BLG-1434}}

\tablehead{\colhead{Parameter} & \colhead{Unit} &
\colhead{Value} &
\colhead{Error} \cr
}
\startdata
$\Delta\theta_{\rm N}$ & mas & $+15.27$ & $0.74$\\
$\Delta\theta_{\rm E}$ & mas & $+84.63$ & $0.76$\\
$\Delta\theta$        & mas & $ 86.00$ & $0.75$\\
$\mu_{\rel,\hel,\rm N}$ & $\masyr$& $+1.719$ & $0.083$\\
$\mu_{\rel,\hel,\rm E}$ & $\masyr$& $+9.469$ & $0.085$\\
$\mu_{\rel,\hel}$ & $\masyr$& $ 9.624$ & $0.084$\\
$K_{\rm L}-K_{\rm S}$ & mag & $-0.754$ & 0.025\\
\hline
\enddata
\tablecomments{$\bmu_{\rel,\hel}=(\Delta\btheta+\pi_\rel\delta \bP_\oplus)/\Delta t$
  where $\delta \bP_\oplus(N,E) = (+0.096,-0.381)=\bP_\oplus(t_{\rm keck})-
  \bP_\oplus(t_0)$ [in au]; $\pi_\rel=0.56\,\mas$.
}
\label{tab:keck}
\end{deluxetable}

\begin{deluxetable}{lcc}
	\tablecolumns{3} \tablewidth{0pc} \tablecaption{\textsc{Microlens Parameters for OGLE-2017-BLG-1434}} 
	\tablehead{ \colhead{Parameters} & 	\colhead{$u_0>0$}   &\colhead{$u_0<0$} 
		} \startdata
  $\chi^2/\rm{dof}$              &17050.216/17051            &17050.581/17051 \\
  $t_0-2457980$                  &4.980 $\pm$ 0.003          &4.980 $\pm$ 0.003 \\
  $u_0$ $(10^{-2})$              &4.442 $\pm$ 0.039          &-4.441 $\pm$ 0.039 \\
  $t_{\rm E}$ $(\rm{days})$      &61.369 $\pm$ 0.471         &61.207 $\pm$ 0.485 \\
  $s$                            &0.978 $\pm$ 0.001          &0.978 $\pm$ 0.001 \\
  $q$ $(10^{-5})$                &6.058 $\pm$ 0.087          &6.092 $\pm$ 0.087 \\
  log $q$ (mean)                 &-4.218 $\pm$ 0.006         &-4.215 $\pm$ 0.006 \\
  $\alpha$ $(\rm{rad})$          &4.556 $\pm$ 0.001          &1.728 $\pm$ 0.001 \\
  $\rho$ $(10^{-4})$             &4.743 $\pm$ 0.048          &4.756 $\pm$ 0.049 \\
  $\pi_{\rm{E},\it{N}}$          &0.095 $\pm$ 0.104          &0.087 $\pm$ 0.106  \\
  $\pi_{\rm{E},\it{E}}$          &0.408 $\pm$ 0.012          &0.412 $\pm$ 0.012 \\
  $\pi_{\rm{E}}$ (mean)          &0.431 $\pm$ 0.024          &0.434 $\pm$ 0.025 \\
  $I_S$ [OGLE]                   &19.928 $\pm$ 0.010         &19.928 $\pm$ 0.010   \\
%  $I_B$ [OGLE]                   &20.014 $\pm$ 0.010         &20.014 $\pm$ 0.010    \\
  $t_*$ $(\rm{hours})$           &0.699 $\pm$ 0.004          &0.699 $\pm$ 0.004   \\
  $t_q$ $(\rm{hours})$           &0.089 $\pm$ 0.001          &0.089 $\pm$ 0.001    \\
  $t_\eff$ $(\rm{hours})$           &65.434 $\pm$ 0.215         &-65.253 $\pm$ 0.187   \\

\enddata
%\tablecomments{}
\label{tab:1434parms}
\end{deluxetable}

%\begin{figure}
%\plotone{../kb1253/KB211253_L1.eps}
%\caption{Light curve and model for KMT-2021-BLG-1253}
%\label{fig:1253lc}
%\end{figure}

\end{document}